\documentclass[10pt,conference]{IEEEtran}
\IEEEoverridecommandlockouts
\usepackage{amsfonts}
\usepackage{bbm}
\usepackage{lettrine}
\usepackage{pdfcomment}

\usepackage{ifpdf}

\usepackage{xcolor}
\usepackage{soul}
\usepackage{cite}
\usepackage{balance}
\usepackage{hyperref}

\hypersetup{colorlinks,linkcolor={black},citecolor={black},urlcolor={black}}

\ifCLASSINFOpdf
   \usepackage[pdftex]{graphicx}
\else
   \usepackage[dvips]{graphicx}
\fi
\usepackage{color}
\usepackage{amsmath}
\usepackage{amsthm}
\usepackage{bm}
\newtheorem{thm}{Theorem}

\usepackage[linesnumbered,ruled,vlined]{algorithm2e}
\let\oldnl\nl
\newcommand{\nonl}{\renewcommand{\nl}{\let\nl\oldnl}}
\SetKwInput{KwInput}{Input}
\SetKwInput{KwOutput}{Output}

\usepackage{algorithmicx, algpseudocode}
\usepackage{diagbox}
\usepackage{array}

\usepackage{array}
\usepackage{fixltx2e}

\usepackage{stfloats}
\usepackage{url}

\usepackage{newtxtext,newtxmath}

\usepackage{pifont}
\usepackage{makecell}

\def\BibTeX{{\rm B\kern-.05em{\sc i\kern-.025em b}\kern-.08em
    T\kern-.1667em\lower.7ex\hbox{E}\kern-.125emX}}
\begin{document}

\title{\Huge{{Handover-Enabled Multi-Timescale Service Offloading in Vehicular Edge Computing}}}

\author{\IEEEauthorblockN{Mohsen Tajallifar}
\IEEEauthorblockA{
\textit{Qatar University}\\
Doha, Qatar \\
mohsen.tajallifar@qu.edu.qa}
\and
\IEEEauthorblockN{Hamid Saeedi}
\IEEEauthorblockA{
\textit{University of Doha for}\\ \textit{Science and Technology}\\
Doha, Qatar \\
hamid.saeedi@udst.edu.qa}
\and
\IEEEauthorblockN{Nizar Zorba}
\IEEEauthorblockA{
\textit{Qatar University}\\
Doha, Qatar \\
nizarz@qu.edu.qa}
\and
\IEEEauthorblockN{Nader Mokari}
\IEEEauthorblockA{
\textit{Tarbiat Modares University}\\
Tehran, Iran \\
nader.mokari@modares.ac.ir}
\thanks{This work was supported by Qatar Research Development and Innovation Council (QRDI) under grant 
ARG01-0511-230129, and by Qatar University under grant IRCC-2024-494.}
}

\maketitle
\begin{abstract}
Vehicular edge computing (VEC) is a critical enabler of low-latency and computation-intensive vehicular applications by offloading tasks from vehicles to edge servers. However, the dynamic nature of vehicular networks poses significant challenges to task offloading schemes. In particular, efficient schemes should address the migration of tasks due to vehicle handover in a mixed-timescale manner, as the computational and radio resources need to be allocated in different timescales. This paper proposes a robust task offloading scheme for VEC within the open radio access network (O-RAN) architecture. The proposed scheme integrates large timescale computational resource allocation (CRA) with moderate timescale task partitioning and small timescale radio resource allocation (RRA) using O-RAN's hierarchical control framework. Our scheme minimizes the network-wide resources under latency constraints that are subjected to demand uncertainty. Large timescale CRA proactively compensates for the migration overhead to maintain the tasks' deadlines. Simulation results show that our robust scheme provides a trade off between resource consumption of non-robust solutions and outage probability of conservative robust solutions.
\end{abstract}


\begin{IEEEkeywords}
Vehicular edge computing, service migration, mixed-timescale optimization, robust optimization, random sampling
\end{IEEEkeywords}

%
\IEEEpeerreviewmaketitle

\section{Introduction}\label{introduction_sec}\noindent

Vehicular edge computing (VEC) provides vehicles with necessary resources for running computation-intensive and ultra-low latency applications such as autonomous driving, real-time video analytics, and augmented reality by using edge servers deployed at roadside units (RSUs) and base stations (BSs) \cite{luo2025joint, abedi2024low}. 



Task offloading is key in VEC, where vehicles send their tasks to edge servers and receive the results after they are executed by the edge servers \cite{yang2025service, tajallifar2021energy, abbas2024efficient}. Conventional schemes assume task characteristics (data size, computation needs, deadlines) are fully known, which is unrealistic in dynamic vehicular environments. Continuous applications generate periodic tasks during motion, preventing perfect knowledge in advance \cite{chang2020offloading}. Also, computational resource allocation (CRA) occurs over large timescales due to time-consuming virtual machine (VM) setup/reconfiguration \cite{xia2018power, tang2019systematic}, creating a mismatch with task dynamics that necessitates robust offloading schemes against tasks' characteristics.

To address uncertainty in task offloading, robust optimization is employed \cite{nguyen2021two}, ensuring reliable operation under worst-case conditions. However, this approach conservatively over-provisions CRs to guarantee deadlines, potentially leading to inefficient resource utilization when resources are constrained.

{Task offloading in vehicular networks is particularly challenging due to vehicle mobility, which may cause rapid departure from the coverage of provisioned edge servers. Conventional schemes rely on service migration between RSUs \cite{luo2025joint, gao2024vrccs}, but migration incurs overhead as tasks must be transferred across servers. Moreover, these schemes often neglect mixed-timescale resource allocation; in practice, hand-overs occur much faster than CRA. Therefore, practical CRAs should proactively deal with migration overhead.}




We propose a robust and resource-efficient service migration scheme for vehicular networks using mixed-timescale optimization in open radio access network (O-RAN) architecture. In particular, a non-real-time RAN intelligent controller (non-RT RIC) handles CRA in large timescale, a near-RT RIC specifies task partitioning in the moderate timescale, and an open central unit (O-CU) performs radio resource allocation (RRA) in small timescale. {Results show that our robust scheme bridges the lower resource consumption of non-robust solutions and the lower outage probability of conservative robust solutions.}

\begin{figure} [t]
\centering
\includegraphics[width=8.5cm]{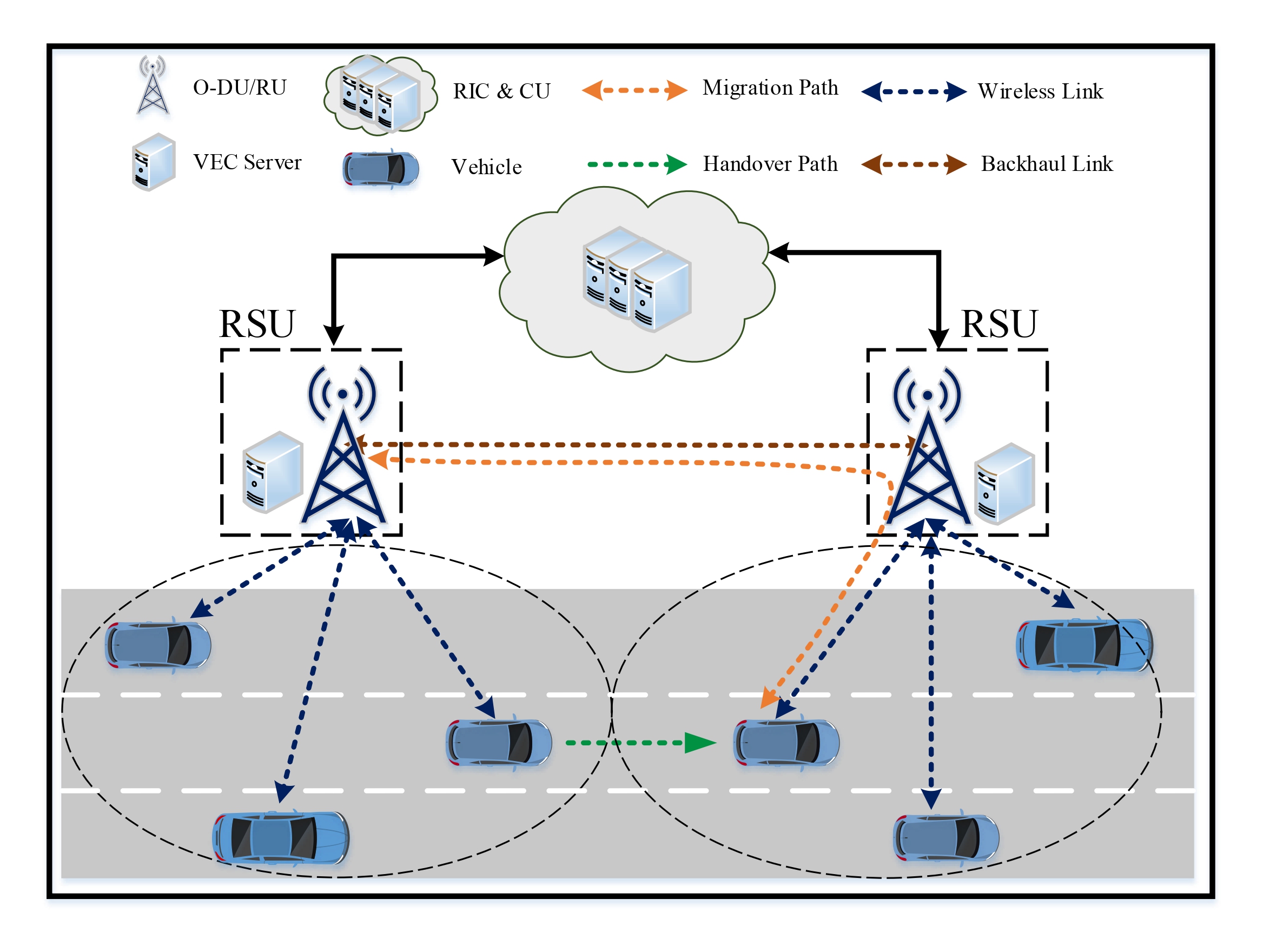}
\caption{The system model comprised of some RSUs controlled by an RIC.}
\label{fig:sys_model}
\end{figure}
The paper is organized as follows. The system model is described in Section \ref{sec:system_model}. The optimization problem is formulated in Section \ref{sec:problem_statement}. Our method for large timescale CRA is developed in Section \ref{sec:robust_cra} while our solution to the small timescale RRA and moderate timescale task partitioning are devised in Section \ref{sec:rra}. The proposed method is evaluated through computer simulations in Section \ref{sec:simulation}. The paper is concluded in Section \ref{sec:conclusion}.

\section{System Model}\label{sec:system_model}\noindent
In this section, we describe different parts of the vehicular network and their collaboration with edge servers for an efficient task offloading scheme.
\vspace{-1em}
\subsection{RAN Model}
\noindent
Fig. \ref{fig:sys_model} illustrates a set of vehicles \( \mathcal{K} = \{1, 2, \dots, K \} \) moving on a road segment of length $L$ served by multiple RSUs. Each RSU consists of an open distributed unit (O-DU) mounted with $H_{\rm DU}$ height for communication with vehicles, plus a VEC server for executing applications. O-DU $r$ serves a subset $\mathcal{K}_r \subset \mathcal{K}$. The O-CU controls O-DUs, coordinating RRA and interference management among vehicles. An RIC, collocated with the O-CU, handles large timescale CRA and moderate timescale task partitioning.
\vspace{-1em}
{\subsection{Multi-Timescale Model}
\noindent We partition the time horizon of the proposed system into three distinct timescales, with specific functions executed at each. CRA is performed by the non-RT RIC over the large timescale every $T_{\rm c}$ seconds, tasks are generated periodically every $T_{\rm g}$ seconds and are partitioned by the near-RT RIC. It follows that $N_{\rm g} = T_{\rm c}/T_{\rm g}$ tasks are generated within each large timescale. Specifically, $T_{\rm c}$ spans several seconds while $T_{\rm g}$ is within the sub-second range \cite{3gppV2X, 3gppenhanced}. Moreover, the O-CU allocates radio resources over the small timescale, with each time slot having a duration of $T_{\rm s}$ in millisecond range. The number of time slots within the moderate timescale is given by $N_{\rm s} = T_{\rm g}/T_{\rm s}$.
}
\subsection{Task Model}
\noindent
Vehicles request services from their associated VEC server via an uplink established by the O-CU. Each vehicle $k$ has a service {\( \mathcal{S}_k = \{s_{k}(t = mT_{\rm g})\,|\, m = 0,1,\cdots,N_{\rm g}-1\} \), where \( s_{k}(mT_{\rm g}) \) denotes the generated task at time instant $t=mT_{\rm g}$.  Each task \( s_k(mT_{\rm g}) \) is characterized by \( \langle D_k(mT_{\rm g}), \delta_k, T^{\rm dd}_k\rangle \), representing input data size, required CPU cycles per bit, and deadline.}

{Tasks are divisible into local and offloaded sub-tasks. near-RT RIC determines the offloading ratio $\lambda_k(mT_{\rm g}) \in [0,1]$, partitioning the task into a VEC server sub-task with size $\lambda_k(mT_{\rm g})D_k(mT_{\rm g})$ and local sub-task with size $(1-\lambda_k(mT_{\rm g}))D_k(mT_{\rm g})$.}


\subsection{Uncertainty Model}
\noindent
When a vehicle requests a service, the non-RT RIC allocates VEC server resources and configures a VM, a time-consuming process \cite{xia2018power, tang2019systematic}. 
VMs are reconfigured every \( T_{\rm c}\) seconds, making exact task characteristics unknown during CRA. However, ranges can be estimated based on service type. The data size lies within
\begin{multline}\label{eq:uncertainty_set}
\mathcal{D} = \bigg\{\bar{D}_{k} + \alpha_{k} \widehat{D}_{k},
\alpha_{k} \in [-1, 1], \forall k;
\quad \sum_{k=1}^K |\alpha_{k}| \le \Gamma\bigg\},
\end{multline}
where  $\bar{D}_{k}$ is the nominal data size, $\widehat{D}_{k}$ the maximum deviation, and $\Gamma \in [0, K]$ the uncertainty budget. When $\Gamma = K$, we have maximum uncertainty, while $\Gamma = 0$ means no uncertainty.
\subsection{Vehicle Motion Model}
\noindent
As shown in Fig. \ref{fig:sys_model}, RSUs cover a road segment of length \( L \) with \( N_{\rm lane} \) lanes (width \( W_{\rm lane} \) each). Vehicles move with speed $\nu_k$, and are equipped with global positioning system receivers. {Vehicle \( k \)'s position on time slot $t$ is represented by \( (x_k(t), y_k(t)) \). The trajectory of vehicle $k$ is denoted by $\mathcal{T}_k = \{(x_k(mT_{\rm g}), y_k(mT_{\rm g})), \, \forall m\}$, which means that we assume constant location during sub-second intervals of length $T_{\rm g}$. Trajectories are either planned by vehicles and declared to the non-RT RIC at the time of offloading request, or they can be predicted by the non-RT RIC via data-driven approaches.}

\subsection{Communication Model}
\noindent
{Upon generation of task \( s_k(mT_{\rm g}) \),} vehicle \( k \) transmits a portion of it via OFDMA uplink. 
For each task, the O-CU allocates sub-carriers using binary variable \( q_{k,n}(t) \). Each sub-carrier serves at most one vehicle per O-DU (no intra-cell interference), but inter-cell interference may occur. The achievable rate is
\begin{multline}\label{eq:inst_rate}
R_k(t) =\sum_{n = 1}^{N_{\rm sc}} B_{\rm sc} \log_2 \bigg( 1 +
\frac{P_{\rm sc}q_{k,n}(t) d_{k,r}^{-\alpha_{\rm PL}}(t) g_{k,n}^r(t)}{N_0 B_{\rm sc} + I_{k,n}(t)} \bigg),
\end{multline}
where \( B_{\rm sc} \), \( N_{\rm sc} \), \( P_{\rm sc} \), \( \alpha_{\rm PL} \), $d_{k,r}(t)$, \( g_{k,n}^r(t) \), and \( N_0 \) represent sub-carrier bandwidth, \textcolor{black}{number of sub-carriers}, power, path-loss exponent, distance, fading coefficient, and noise density, respectively. {Moreover, $I_{k,n}(t) =  \sum_{k'\in \mathcal{K}/\mathcal{K}_r}P_{\rm sc}q_{k',n}(t)d_{k',r}^{-\alpha_{\rm PL}}(t)g_{k',n}^r(t)$ is the interference.} Sub-carrier allocation constraints are
\begin{equation} \label{eq:carrier}
\sum_{k\in \mathcal{K}_r} \sum_{n = 1}^{N_{\rm sc}} q_{k,n}(t) \leq N_{\rm sc}, \quad \forall r, \forall t,
\end{equation}
\begin{equation} \label{eq:carrier_cell}
\sum_{k \in \mathcal{K}_r} q_{k,n}(t) \leq 1, \quad \forall n, \forall r, \forall t,
\end{equation}
\textcolor{black}{where the first constraint insures that the allocated sub-carriers do not exceed the available sub-carriers and the second constraint ensures no intra-cell interference.}

\subsection{Queuing Model}\noindent
The data transferred from vehicle \( k \) to its connected O-DU in time slot \( t \) is \( T_{\rm s} R_k(t)\), which is generally smaller than $\lambda_k(t)D_k(t)$. Therefore, the remaining data of each sub-task should be uploaded in subsequent time slots. This situation resembles a queuing system of $K$ queues with backlog $Q_k(t)$ for vehicle $k$ in time slot $t$. The queue evolves as
{\color{black}\begin{multline}\label{eq:actual_queue}
\Psi_k(t+1) = \\\max \bigg\{\Psi_k(t) - T_{\rm s} R_k(t) + \mathbbm{1}(t = mT_{\rm g})\lambda_k(mT_{\rm g})D_k(mT_{\rm g}), 0\bigg\}, \\
\forall m \in \{0,1,\cdots N_{\rm g}\},
\end{multline}}
where $\mathbbm{1}(.)$ is an indicator function, \textcolor{black}{which returns one when its argument is true and zero otherwise.} Note that the data arrival occurs on $t=mT_{\rm g}$ time slot upon generation of each task. {Tasks in vehicular applications contain sensory data and are periodically renewed. Hence, tasks that are not transmitted before the generation of subsequent tasks are discarded, making the buffer size of each queue equal to the maximum data size of tasks in each service.}

{\subsection{Migration Model}
\noindent Vehicles may leave the coverage of a source RSU and enter that of the target RSU, with seamless connectivity ensured by DU handover. However, upon entering the target RSU, vehicles are not immediately allocated CRs because VM configuration is significantly slower than handover. Thus, newly arrived vehicles continue offloading to their previously allocated VMs at source RSUs. We define the RSU providing communication resources as the connected RSU, and the RSU offering computational resources as the serving RSU. Since a vehicle may traverse multiple RSUs when $T_{\rm c}$ is large, the connected and serving RSUs are not necessarily adjacent.

Task migration is required when the connected and serving RSUs differ, adding overhead to the offloading latency depending on backhaul capacity and RSU distance. Specifically, the migration delay for vehicle $k$'s task generated in period $m$ is modeled as
\begin{multline}
    T^{\rm mig}_k(mT_{\rm g}) = \\
    \begin{cases}
0, \quad \text{if} \quad r_k(mT_{\rm g}) = r_k(0)\\[0.3 cm]
 \frac{\lambda_k(mT_{\rm g})D_k(mT_{\rm g})}{B_{\rm bh}} + \varrho^{\rm mig}|r_k(mT_{\rm g}) - r_k(0)|, \\ 
 \text{if} \quad r_k(mT_{\rm g}) \neq r_k(0) \,\,\&\, \,\lambda_k(mT_{\rm g}) > 0,
\end{cases}
\end{multline}
where $r_k(mT_{\rm g})$ is the connected RSU of vehicle $k$ in period $m$, $B_{\rm bh}$ is the backhaul bandwidth, $\varrho^{\rm mig}$ is the migration latency coefficient, and $|r_k(mT_{\rm g}) - r_k(0)|$ is the number of hops between the connected and serving RSUs. We assume connected RSUs remain fixed within each generation period but may change across periods.}

\subsection{Computation Model}
\noindent
The offloaded sub-task is executed on a VEC server VM with resources \( f_k^{\rm vec} \) allocated by the non-RT TIC. The execution delay of {task $s_k(mT_{\rm g})$ is \( T_k^{\rm vec}(mT_{\rm g}) = \lambda_k(mT_{\rm g})\frac{\delta_k D_k(mT_{\rm g})}{f_k^{\rm vec}} \)}, and CRA must satisfy
\begin{equation} \label{eq:capacity}
\sum_{k\in \mathcal{K}_r} f_k^{\rm vec} \leq C_{\rm max}, \forall r
\end{equation}
where \( C_{\rm max} \) is the total VEC server capacity. The local sub-task is executed on the vehicle's on-board unit (\( f_k^{\rm loc} \)) with delay {$T_k^{\rm loc}(mT_{\rm g}) = \left(1-\lambda_k(mT_{\rm g})\right)\frac{\delta_k D_k(mT_{\rm g})}{f_k^{\rm loc}}$}.
\subsection{Latency Model}
\noindent
Total offloading latency combines uplink transmission \( T^{\rm up}_k(mT_{\rm g}) \) and VEC execution \( T^{\rm vec}_k(mT_{\rm g}) \). The uplink transmission latency is dependent on the number of time slots required to finish the transmission of the entire sub-tasks' data, and can be characterized as
\begin{equation} \label{eq:uplink}
T^{\rm up}_k(mT_{\rm g}) = \sum_{t = mN_{\rm s}}^{(m+1)N_{\rm s}-1} T_{\rm s}\gamma_k(t), \forall k,
\end{equation}
where \textcolor{black}{$\gamma_k(t) = \min \{\frac{\Psi_k(t)}{T_{\rm s}R_k(t)} , 1 \}$}, i.e., if the size of the queue backlog is larger than the offered data rate on time slot $t$, one time slot length is added to the uplink transmission latency. Otherwise, the added latency would be proportional to \textcolor{black}{$\frac{\Psi_k(t)}{T_{\rm s}R_k(t)}$}.
The downlink transmission delay is negligible due to smaller output data size and higher DU power. Thus, total offloading delay is {\( T^{\rm up}_k(mT_{\rm g}) + T^{\rm mig}_k(mT_{\rm g}) + T^{\rm vec}_k(mT_{\rm g}) \), and total task execution latency is $T^{\rm off}_k(mT_{\rm g}) = \max \, \big\{ T^{\rm up}_k(mT_{\rm g}) + T_k^{\rm mig}( mT_{\rm g}) + T^{\rm vec}_k(mT_{\rm g}), \, T^{\rm loc}_k(mT_{\rm g})\big\}$.}
\subsection{Cost Model}
\noindent
We minimize resource consumption by combining {average per time slot bandwidth and computational costs
\begin{equation}\label{eq:objective_resource}
\mathcal{C}(T_{\rm c}) = \frac{\zeta}{N_{\rm s}N_{\rm g}}\sum_{t = 0}^{N_{\rm s}N_{\rm g}-1}\sum_{k = 1}^K \sum_{n = 1}^{N_{\rm sc}}\, q_{k,n}(t) + (1-\zeta)\sum_{k = 1}^K f_k^{\rm vec},
\end{equation}}
where $\zeta \in (0,1)$ is a weight.
\section{Problem Statement}\label{sec:problem_statement}
\noindent
Our objective is to determine the optimal RRA every $T_{\rm s}$, task partitioning ratio every $T_{\rm g}$ seconds, and the optimal CRA every $T_{\rm c}$ seconds, by minimizing the resource consumption while keeping the worst-case latency of all tasks under the deadline in the presence of demand uncertainty.

The optimization problem is formulated as follows
{\begin{equation}\label{eq:joint_problem}
    \begin{aligned}
\underset{{\bf Q}(t), \, {\bf f}^{\rm vec}, \, {\boldsymbol\lambda}(mT_{\rm g})}{\min} \qquad\qquad\qquad\qquad\qquad\qquad\qquad &\hspace{-10em}\mathcal{C}(T_{\rm c}) \\        
\text{subject to}\qquad\qquad\qquad\qquad\qquad\qquad\qquad\qquad&\\\qquad\begin{cases}
T_k^{\rm off}(mT_{\rm g})\le T_k^{\rm dd}, \quad \forall k,m, \,\forall \{D_k\} \in \mathcal{D}\\
 \eqref{eq:carrier}, \eqref{eq:carrier_cell}, \eqref{eq:capacity},
\end{cases}
    \end{aligned}
\end{equation}
where ${\bf Q}(t)$, ${\bf f}^{\rm vec}$, and ${\boldsymbol\lambda}(mT_{\rm g})$ indicate total sub-carrier allocation, task partitioning, and CRA arrays, respectively.}

{The optimization problem in \eqref{eq:joint_problem} involves mixed-timescale optimization, which is addressed by first solving a large timescale optimization problem and then solving a joint moderate and small timescale optimization problem, as discussed below.}
\subsection{Large Timescale Optimization}\noindent

{Vehicles may leave the coverage of their serving RSU in the large timescale. Therefore, we need to take the possible migration latency overhead into account.
To do so, we need to determine which vehicles possibly experience at least one handover during the large timescale. We define a migration indicator vector $\bf{I}^{\rm mig}$ to show whether each vehicle experiences a handover or not. The $k^{\rm th}$ element of $\bf{I}^{\rm mig}$ is defined as
\begin{equation}
    I^{\rm mig}_k = \begin{cases}
        1, \quad  |\mathcal{R}_k| = 1\\
        0, \quad |\mathcal{R}_k| > 1
    \end{cases}
\end{equation}
where $\mathcal{R}_k$ is the non-empty set of all connected RSUs to vehicle $k$ in the large timescale. Note that $\mathcal{R}_k$ is simply derived at the time of CRA from the trajectory $\mathcal{T}_k$ and the coverage area of RSUs.}

We define hypothetical optimization variables $\bar{q}_{k,n}$ for sub-carrier allocation and $\bar{\lambda}_k$ for task partitioning that remain constant at the large timescale. {Since large timescale CRA depends on task partitioning and RRA that are influenced by fast-varying channel conditions, we use ergodic rates instead of instantaneous rates. The ergodic rate is $\bar{R}_k = \mathbb{E}_g\{R_k(t)\}$.}
The large timescale optimization problem is
{\begin{equation}\label{eq:large_problem}
    \begin{aligned}
    \underset{\bar{\bf Q},\, {\bf f}^{\rm vec}, \,\bar{{\boldsymbol\lambda}}}{\min} \qquad\qquad\qquad\qquad\qquad\qquad\qquad &\hspace{-10em} \gamma\sum_{k = 1}^K \sum_{n = 1}^{N_{\rm sc}}\, \bar{q}_{k,n} + (1-\gamma)\sum_{k = 1}^K f_k^{\rm vec}\\        
\text{subject to}\qquad\qquad\qquad\qquad\qquad\qquad\qquad&\\\qquad\begin{cases}
\bar{\lambda}_k D_k\left(\frac{1}{\bar{R}_k} + \frac{\delta_k}{f_k^{\rm vec}} + \frac{I^{\rm mig}_k}{B_{\rm bh}}\right) +\\
\varrho^{\rm mig}h^{\rm max}_k I^{\rm mig}_k \le T_k^{\rm dd}, \, \forall k, \,  \{D_{k}\} \in \mathcal{D}\\
 \left(1 - \bar{\lambda}_k\right) \delta_k \frac{D_k}{f_k^{\rm loc}} \le T_k^{\rm dd}, \, \forall k, \, \{D_{k}\} \in \mathcal{D}\\
 \eqref{eq:carrier}, \eqref{eq:carrier_cell}, \eqref{eq:capacity},
    \end{cases}
    \end{aligned}
\end{equation}
\noindent where $h_k^{\rm max}$ is the maximum handovers that vehicle $k$ experiences. Note that we drop the sum over time slots in the objective function, as we assume average values over both moderate and small timescales.

After solving, the non-RT RIC sends the CRA result ${\bf f}^{\rm vec}$ to VEC servers, where their VMs are configured accordingly.}
\subsection{Moderate and Small Timescale Optimization}\noindent
Upon generation of each task every $T_{\rm g}$ seconds, vehicles send their task characteristics to the RIC. With task characteristics and $\bf {f}^{\rm vec}$ in hand, the near-RT RIC performs task partitioning and sends the results to O-CU for RRA by solving the small timescale problem.
The moderate and small timescale optimization problem is \eqref{eq:joint_problem} when solved only for ${\bf Q}(t)$ and ${\boldsymbol\lambda}(mT_{\rm g})$.
\section{Robust CRA}\label{sec:robust_cra}
\noindent 
This section develops a scheme for large timescale robust CRA by solving problem \eqref{eq:large_problem}, which involves uncertainty, and is non-convex due to variable coupling and the non-convexity of the ergodic rate with respect to \(\bar{q}_{k,n}\).

{The optimization problem \eqref{eq:large_problem} contains infinitely many constraints due to uncertain task data sizes, i.e., latency constraints must hold for all data sizes in the uncertainty set $\mathcal{D}$. A common approach is to enforce feasibility under the worst-case parameters. For instance, the cutting-set method \cite{mutapcic2009cutting} alternates between allocating resources for sampled parameters from $\mathcal{D}$ and identifying the worst-case parameters, repeating until all constraints are satisfied for previously identified samples. However, as actual data sizes rarely coincide with worst-case values, this approach often leads to resource over-provisioning.  

To mitigate this, we propose a random sampling approach that enforces latency constraints for randomly selected task data sizes from $\mathcal{D}$. The number of samples, $M_{\rm s}$, is a design parameter: larger $M_{\rm s}$ yields more conservative CRA, while smaller $M_{\rm s}$ risks deadline violations.  

Accordingly, we reformulate problem \eqref{eq:large_problem} by replacing $\mathcal{D}$ with the sampled set $\widetilde{\mathcal{D}}$. Each latency constraint is thus expanded into $M_{\rm s}$ constraints. In addition, we introduce auxiliary variables $\varphi_k$ to decouple \( \bar{q}_{k,n}\) from \( f_k^{\rm vec} \) by replacing $\frac{1}{{\bar R}_k}$ with $\varphi_k$, and ensuring $\frac{1}{{\bar R}_k}\le \varphi_k$.} 

\begin{thm}\label{thm:lambda}
Both latency constraints of problem \eqref{eq:large_problem} are active at the optimal solution point $\{\bar{\lambda}_k^\star\}$, $\{\varphi_k^\star\}$, and $\{f_k^{{\rm vec}, \star}\}$.
\end{thm}
\begin{proof}
Omitted due to space limitation.
\end{proof}
According to Theorem \ref{thm:lambda}, we obtain the optimal task partitioning variable as
\begin{equation}\label{eq:lambda_large}
\bar{\lambda}_k^\star = \max\left\{0 , 1- \frac{T_k^{\rm dd}f_k^{\rm loc}}{ D_k \delta_k}\right\}.
\end{equation}

Having obtained the $\bar{\lambda}_k^\star$, we now address the the non-convexity of the ergodic rate. To find the expected value of the achievable data rate, we note that the channels in vehicular networks typically have a dominant line-of-sight (LoS) component, characterized by the K-factor of the Rician distribution. When the K-factor is large, the probability distribution function is centered around its mean value. Besides, the rate expression in \eqref{eq:inst_rate} is a function of the distance between vehicles and the RSU $r$, which varies every $T_{\rm g}$. Therefore, we consider the average rate over various task generation periods. Overall, we get the average approximated rate as
\begin{multline}\label{eq:rate_average}
\widetilde{R}_k = \frac{1}{N_{\rm g}}\sum_{m = 0}^{N_{\rm g}-1}\sum_{n = 1}^{N_{\rm sc}} B_{\rm sc} \log_2 \bigg( 1 +
\frac{P_{\rm sc}\bar{q}_{k,n} d_{k,r}^{-\alpha_{\rm PL}}(mT_{\rm g}) \bar{g}}{N_0 B_{\rm sc}+ \bar{I}(mT_{\rm g})} \bigg),
\end{multline}
where $\bar{I}(mT_{\rm g}) = \sum_{k'\in \mathcal{K}/\mathcal{K}_r}P_{\rm sc}\bar{q}_{k',n}d_{k',r}^{-\alpha_{\rm PL}}(mT_{\rm g})\bar{g}$, $d_{k,r}(mT_{\rm g})$ is the distance between vehicle $k$ and RSU $r$ in task generation period $m$, $\bar{g} = \mathbb{E}_g\{g_{k',n}^r(t)\} = \mathbb{E}_g\{g_{k,n}^r(t)\}$ is the average of small fading channel and is given by $\bar{g} = \sqrt{\frac{\pi}{4(K_{\rm f} + 1)}}\mathcal{L}_{1/2}(-K_{\rm f})$, and $\mathcal{L}_{1/2}(.)$ is the \textcolor{black}{Laguerre function \cite{simon2004digital}.}

We make $\widetilde{R}_k$ in \eqref{eq:rate_average} concave w.r.t $\bar{q}_{k,n}$ by relaxing the binary constraints to $0 \le \bar{q}_{k,n} \le 1$, and by employing the convex-concave procedure (CCP), an iterative approach that updates a concave approximation of the rate expression as the difference of two $\log(.)$ functions \cite{lipp2016variations}. In each iteration, CCP linearizes the second $\log(.)$ function. Therefore, a concave approximation of \eqref{eq:rate_average} is obtained because the sum of $\log(.)$ and linear functions is concave. The details of CCP are omitted due to space limitation.

\section{Sub-carrier Allocation And Task Partitioning}\label{sec:rra}
\noindent Here we solve \eqref{eq:joint_problem} for sub-carrier allocation ${\bf Q}(t)$ every $T_s$ seconds and task partitioning $\boldsymbol{\lambda}(mT_{\rm g})$ every $T_{\rm g}$ seconds.
\subsection{Task Partitioning}\noindent
{Upon task generation, vehicles send their characteristics to the O-CU, which allocates sub-carriers across DUs. Since actual tasks may be \emph{worse} than random samples in $\widetilde{\mathcal{D}}$, outages may occur. In such cases, partitioning ratios must be adjusted so that both latency constraints remain active. The ratio that ensures equal VEC server and local latencies is given by 
\begin{equation}\label{eq:partition_moderate}
\lambda_k^\star(mT_{\rm g}) =\frac{\frac{\delta_k}{f^{\rm loc}_k} - D_k^{-1}(mT_{\rm g}) \varrho^{\rm mig}h^{\rm max}_k I^{\rm mig}_k}{\widetilde{R}_k^{-1}(mT_{\rm g})+ \frac{\delta_k}{f_k^{\rm vec}} + \frac{I^{\rm mig}_k}{B_{\rm bh}}+ \frac{\delta_k}{f^{\rm loc}_k}},
\end{equation}
where $\widetilde{R}_k(mT_{\rm g})$ is the average rate in \eqref{eq:rate_average} for period $m$ available from large timescale CRA. If no outage is expected, partitioning ratios remain at their large timescale values, i.e., $\lambda_k^\star(mT_{\rm g}) = \bar{\lambda}_k^\star$.}

\subsection{Sub-carrier Allocation}\noindent
{Given $\bf{f}^{\rm vec}$ and ${\boldsymbol\lambda}^\star(mT_{\rm g})$, the small timescale optimization problem is
\begin{equation}\label{eq:mixed_problem_modified}
    \begin{aligned}
    \underset{\bf{Q}(t)}{\min} \quad & \sum_{t = 0}^{N_{\rm g}N_{\rm s}-1}\sum_{k = 1}^K \sum_{n = 1}^{N_{\rm sc}} q_{k,n}(t) \\        
 \text{subject to} \quad & \begin{cases} 
\sum_{t = mN_{\rm s}}^{(m+1)N_{\rm s}-1} T_{\rm s}\gamma_k(t) \le \widetilde{T}_k^{\rm dd}(mT_{\rm g}), \, \forall k , m\\
\eqref{eq:carrier}, \eqref{eq:carrier_cell},\\
\end{cases}
    \end{aligned}
\end{equation}
where $\widetilde{T}_k^{\rm dd}(mT_{\rm g}) = \max\{ T_k^{\rm dd} - T_k^{\rm vec}(mT_{\rm g}) - T_k^{\rm mig}(mT_{\rm g}), \,T_{\rm s}\}$ is the delay budget of vehicle $k$ for task $m$. If $\widetilde{T}_k^{\rm dd}(mT_{\rm g})<0$, the task misses its deadline, and RRA must transmit it as quickly as possible.

Solving \eqref{eq:mixed_problem_modified} requires CSI of all slots in period $m$, but only present and past CSI is available. Thus, we adopt a per-slot opportunistic approach. Since vehicle $k$ must send $\lambda_k(mT_{\rm g})D_k(mT_{\rm g})$ bits within $\widetilde{T}_k^{\rm dd}(mT_{\rm g})$, the uplink delay constraint is met when $R_k(t) \ge R_k^{\rm trg}(mT_{\rm g}) = \frac{\lambda_k(mT_{\rm g})D_k(mT_{\rm g})}{\widetilde{T}_k^{\rm dd}(mT_{\rm g})}$ for all slots in period $m$.  

If the constraint above is infeasible due to small $\widetilde{T}_k^{\rm dd}(mT_{\rm g})$, we introduce a non-negative auxiliary variable $\rho_k(t)$ to relax the constraint, and penalizing violations in the objective. Thus, the uplink constraint becomes $R_k(t) \ge R_k^{\rm trg}(mT_{\rm g}) - \rho_k(t)$. When $\rho_k(t) \ge 0$, subsequent slots should compensate for rate shortages, yielding the opportunistic RRA
\begin{equation}\label{eq:mixed_problem_heuristic}
    \begin{aligned}
    \underset{{\bf Q}(t),{\boldsymbol\rho}(t)}{\min} \quad & \psi\sum_{k = 1}^K \sum_{n = 1}^{N_{\rm sc}} q_{k,n}(t) + (1-\psi) \sum_{k = 1}^K\rho_k(t)\\        
 \text{subject to} \quad & \begin{cases} 
R(t) \ge R_k^{\rm trg}(mT_{\rm g}) - \rho_k(t) + \rho_k(t-1), \, \forall k\\
\eqref{eq:carrier}, \eqref{eq:carrier_cell},\\
\end{cases}
    \end{aligned}
\end{equation}
with $\rho_k(mN_s-1)=0$ and $\psi$ a small positive weight ensuring feasibility.} The above problem is non-convex, but can be convexified via binary relaxation and CCP.
\begin{table}
\caption{Simulation Setup}
\label{tab:setup}
\centering
\begin{tabular}{cc|cc}
\hline
Parameter & Value & Parameter & Value\\
\hline
$K$ & $20$ & $N_{\rm sc}$ & $10$\\
$R$ & $4$ & $N_0$ & $-163$ dBm/Hz\\
$\bar{D}_k$ & $U(0.8,1.2)$ Mbits, $\forall k$ & $K_{\rm f}$ & $5$\\
$\widehat{D}_k$ & $0.2$ Mbits, $\forall k$ & $\alpha_{\rm PL}$ & $2.5$\\
$\Gamma$ & $20$ & $L$ & $2$ Km\\
$\zeta$ & $0.9$ & $B_{\rm bh}$ & $100$ Mbps \\
$\varrho^{\rm mig}$ & $20$ ms & $\sigma_{\rm x}$ & $1$ m/s\\
$N_{\rm lane}$ & $4$ & $W_{\rm lane}$ & $10$ m\\
$T_{\rm s}$ & $10$ ms & $\sigma_{\rm y}$ & $0.1$ m/s\\
$T_{\rm g}$ & $250$ ms & $H_{\rm DU}$ & $20$ m\\
$T_{\rm c}$ & $5$ sec & $v_k$ & $U(20, 35)$ m/s\\
$f_k^{\rm loc}$ & $2$ GHz, $\forall k$ & $P_{\rm sc}$ & $23$ dBm\\
$C_{\rm max}$ & $20$ GHz & $B_{\rm sc}$ & $1$ MHz\\
\hline
\end{tabular}
\end{table}
\section{Simulation Results}\label{sec:simulation}\noindent
We evaluate the performance of our proposed service migration scheme with parameters in Table \ref{tab:setup}. We assume that vehicles move with a constant velocity in each period, but velocities may change across periods. The amount of change is derived from a Gaussian noise in both horizontal and vertical directions, respectively with standard deviations $\sigma_{\rm x}$ and $\sigma_{\rm y}$.
\begin{figure} [!b]
\centering
\includegraphics[width=8.5cm]{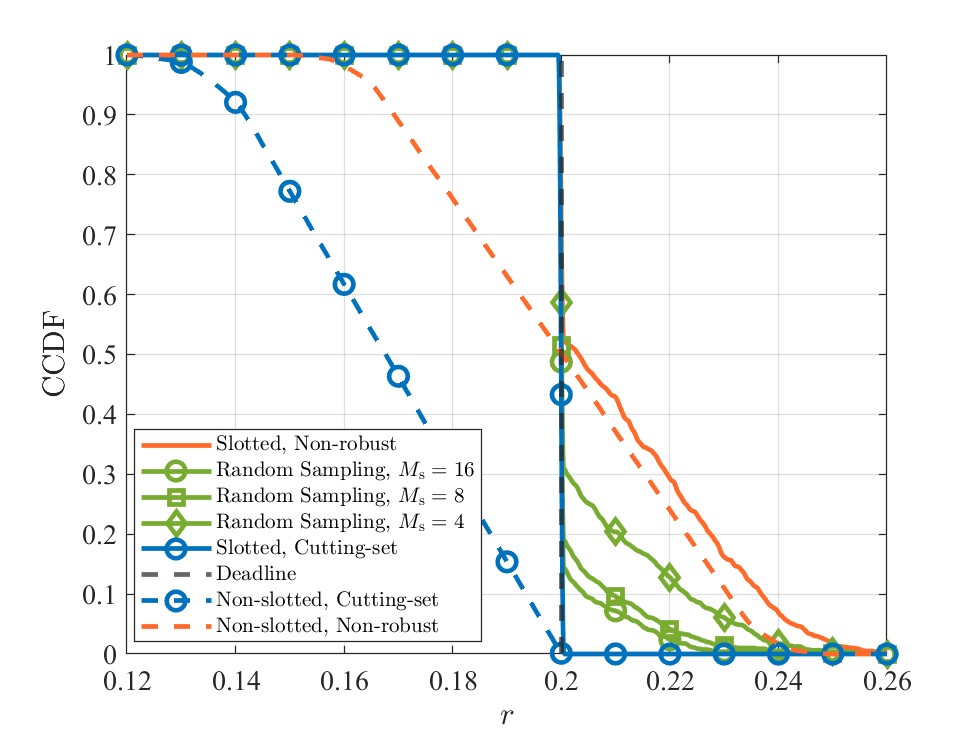}
\caption{CCDF of robust and non-robust solutions.}
\label{fig:ccdf_large}
\end{figure}

{First, we compare robust and non-robust schemes against demand uncertainty. Fig. \ref{fig:ccdf_large} shows the complementary cumulative distribution function of various schemes. With deadlines set to 0.2 seconds and data sizes generated within the uncertainty set, the non-slotted and slotted cutting-set solutions achieve zero outage probability (no latency violations), but the conservatism of non-slotted solution is evident in its unnecessarily low latency for many non-worst-case realizations. The non-robust method ($M_{\rm s} = 1$) performs worst with about $50\%$ outage probability. The slotted random sampling shows various levels of outage probability depending on $M_{\rm s}$. In particular, increasing $M_{\rm s}$ lowers the outage probability. In other words, the random sampling provides a trade off between non-robust and robust solutions by adjusting $M_{\rm s}$. Moreover, slotted robust solutions achieve zero outage probability without being conservative as the achieved latencies are close to the deadline.}

\begin{figure} [h!]
\centering
\includegraphics[width=8.5cm]{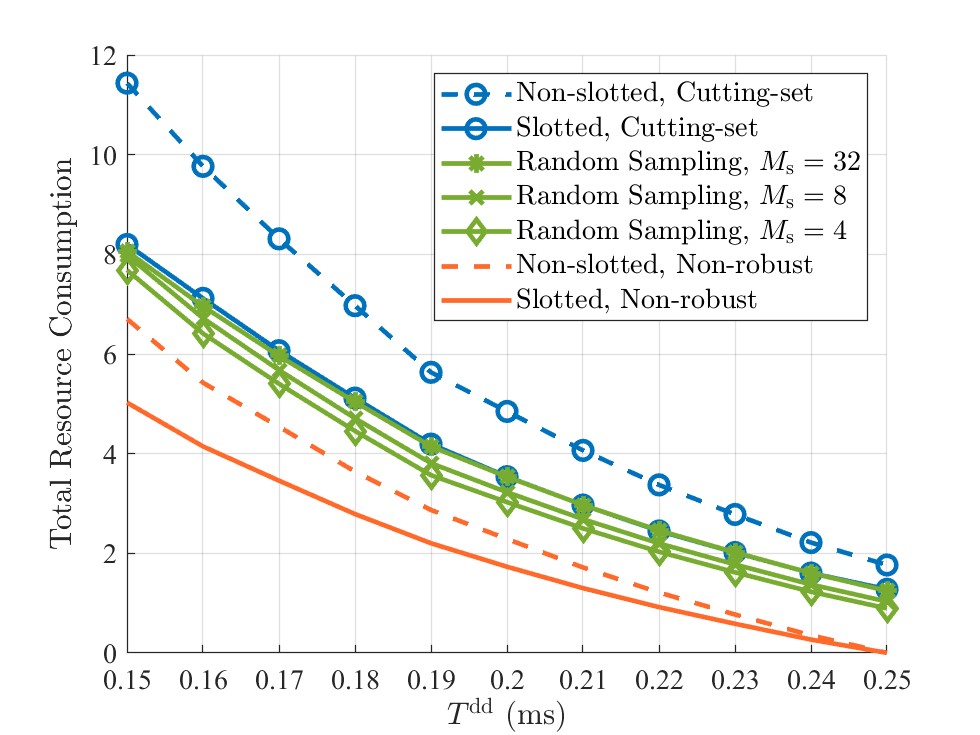}
\caption{Resource consumption vs. tasks' deadline.}
\label{fig:total_resource}
\end{figure}


%

Fig. \ref{fig:total_resource} compares the resource consumption of various schemes. Our slotted robust schemes outperform the non-slotted robust ones. That is, the small timescale RRA and moderate timescale task partitioning can overcome the conservatism of non-slotted robust solutions. Moreover, all the robust schemes consume more resources than the non-robust scheme, which means that robustness comes at the cost of more resource usage. Moreover, we observe that random sampling schemes consume less power than cutting-set method. From Figs. \ref{fig:ccdf_large} and \ref{fig:total_resource}, we conclude that the random sampling bridges the lower power consumption of non-robust schemes and lower outage probability of cutting-set method.

\begin{figure} [h!]
\centering
\includegraphics[width=8.5cm]{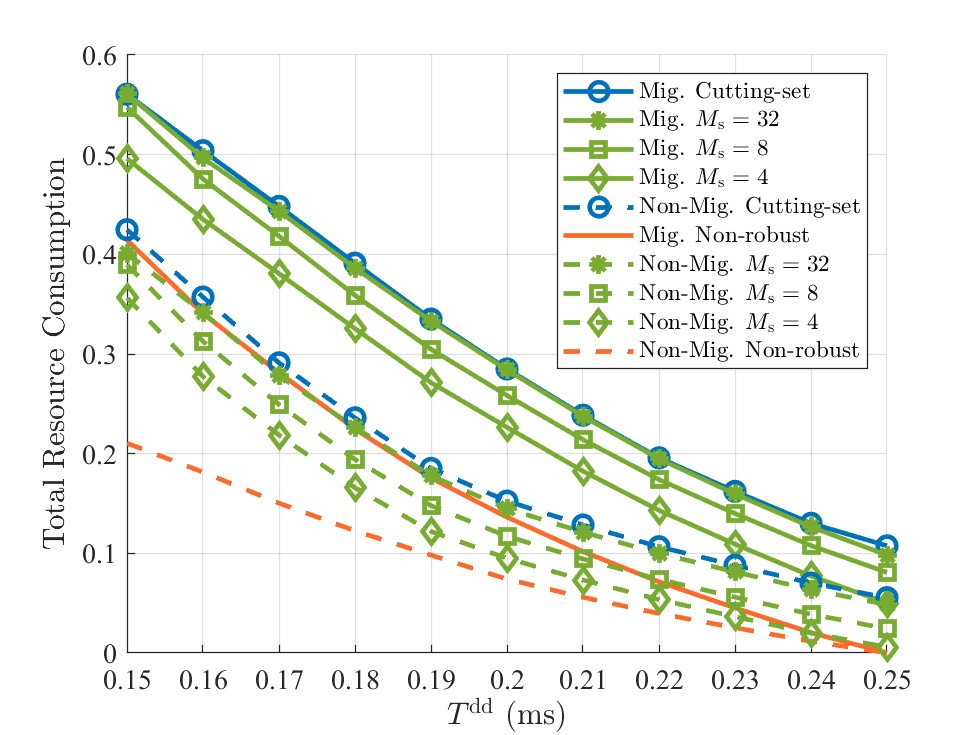}
\caption{Average resource consumption of migrated vs. non-migrated tasks.}
\label{fig:resource_migration}
\end{figure}

{We evaluate the impact of handover in Fig. \ref{fig:resource_migration}. The resource consumption of migrated tasks is higher than that of non-migrated tasks. This indicates that our robust scheme proactively secures sufficient resources for migrated tasks, and the migration overhead is compensated for by higher resource usage.}

\section{Conclusion}\label{sec:conclusion}
{In this paper, we proposed a mixed-timescale optimization framework for service migration in vehicular networks. We performed large timescale CRA to be robust against demand uncertainty and compensating for the migration overhead. Our small timescale RRA bridges the lower resource consumption of non-robust solutions and the lower outage probability of robust solutions. Results showed that our robust scheme exhibits no outage and the conservativeness of robust CRA is compensated by mixed-timescale resource allocation. Moreover, our scheme proactively allocates resources to compensate for migration overhead.}

\ifCLASSOPTIONcaptionsoff
  \newpage
\fi



%
%
%

\bibliographystyle{ieeetr}
\balance
\bibliography{citation_v2x}{}

\end{document}